\documentclass[%
 aip,
 amsmath,amssymb,
 reprint,%
]{article}
\usepackage{amsmath}
\usepackage{graphicx}
\usepackage{dcolumn}
\usepackage{bm}
\usepackage{here}
\usepackage[utf8]{inputenc}
\usepackage[T1]{fontenc}
\usepackage{mathptmx}
\usepackage{etoolbox}
\usepackage{diagbox}
\begin{document}


\title{Formation of a Bent Airborne Gas Transport Path Using Multiple Straight Acoustic Streaming Paths}
\author{Zhangchi Fang, Keisuke Hasegawa\footnote{Saitama University, keisuke@mech.saitama-u.ac.jp}}%

\date{\today}
\maketitle

\begin{abstract}
With the advent of airborne ultrasonic phased arrays, researchers have actively pursued a wide range of applications that use midair nonlinear acoustic effects in recent years.
One such effect is acoustic streaming, where the acoustic power of an ultrasonic beam accelerates the surrounding medium and induces a narrow stretching flow far from the ultrasound emitters.
By virtue of this characteristic, transport paths for gaseous substances that circumvent room obstacles can be formed, potentially enabling ultrasonic indoor air management systems that work in conjunction with existing air-conditioning and ventilation equipment.
To examine the feasibility of this concept, we experimentally demonstrated that two straight acoustic streaming paths can be combined to form an air transport path that perpendicularly bends in the middle to bypass obstacles.
We found that appropriately controlling the velocity distribution along the two acoustic streaming paths through ultrasonic wavefront synthesis is essential for transferring gases from one acoustic streaming path to the other. 
The formed acoustic streaming path had a diameter of approximately several tens of millimeters at its smallest and a length of approximately one meter, with a flow velocity of up to 0.6~m/s.
Furthermore, the direction of acoustic streaming can be altered electronically in an instantaneous manner, allowing the transport paths to be designed according to obstacle locations.
This study extends acoustic streaming, whose applications have thus far been limited, to three-dimensional and flexible air manipulation, thereby opening a new application domain of ultrasound-based indoor air engineering for improving human comfort and safety.
\end{abstract}

High-intensity sound wave propagation through a medium gives rise to nonlinear acoustic phenomena such as acoustic radiation force\cite{Hamilton2024,Sarvazyan2021}, parametric arrays\cite{Westervelt1963}, and acoustic streaming\cite{Eckart1948}. 
Parametric arrays have been utilized in room environments in such applications as highly directional audible sound reproduction\cite{Yoneyama1983,Gan2012,Momoki2025} and acoustic sensing\cite{Merkel2013,Kozuka2025}.
The advent of airborne ultrasonic phased arrays\cite{Hoshi2010,Carter2013,Suzuki2021} has enabled applications such as acoustic levitation and manipulation of objects\cite{Furumoto2019,Momoki2026,Mulot2025} as well as midair haptic presentation\cite{Hoshi2010,Hasegawa2018Haptics,Monnai2014,Ezcurdia2022,Sugawara2025}.
Acoustic streaming has also been studied for many years \cite{Nyborg2024,Wiklund2012} and utilized primarily for fluid control in liquids and microfluidic channels. 
Its applications have been explored for fluid mixing, circulation, and transport, as well as for the manipulation of microparticles and biological cells\cite{Wiklund2012,Stringer2023,Ozcelik2018}.
The formation of aerial long-range flows in free space over distances exceeding the acoustic wavelength has also been demonstrated using long and narrow Eckart streaming (sound-driven flows longer than the wavelength) by airborne ultrasonic Bessel beams, with electronic control of its propagation direction\cite{Hasegawa2017}. The development of applications for human-occupied indoor environments, however, remains unexplored except for a few preceding cases.

Unlike conventional airflow generation methods using fans or nozzles, acoustic streaming gives momentum to the air along the propagation path of an ultrasonic beam.
As a result, it can form a narrow and elongated localized air transport path away from the ultrasound-emitting device.
Currently, ventilation and air-conditioning systems supply and exhaust air through inlets and outlets installed on ceilings, walls, or floors\cite{Nielsen2006,Seppanen2008,Cao2014}.
Because airflow is influenced by the arrangement of supply openings and flow paths, indoor circulation patterns, thermal loads, and obstacles, selective air delivery to a distant specific location or occupant along a fixed transport pathway is difficult.
Personal ventilation has been proposed to partially address this issue.
However, because it requires airflow sources to be placed near every user, its range of applications remains highly limited\cite{Melikov2004,Kaczmarczyk2004}.
We focused on the possibility that acoustic streaming could realize remote, personalized air control with a more practical setup.
By utilizing straight acoustic streaming paths, applications such as remote olfactory presentation\cite{Hasegawa2018Fragrance} and the suppression of direct exposure to infectious aerosols\cite{Nagata2024,Hashimoto2024} have been demonstrated without airflow-generation devices near users.
These applications can transport gaseous substances to the intended user without affecting other occupants.
Therefore, by combining acoustic streaming with existing ventilation and air-conditioning systems, it will be possible to guide conditioned or clean air selectively to specific occupants.
However, in typical indoor environments containing obstacles such as furniture, this cannot be adequately achieved using only isolated straight acoustic streaming paths employed in previous studies.
Although attempts have been made to realize curved airflow paths\cite{Hasegawa2019}, the achievable curvature is small, limiting their practical utility.

Therefore, in this study, we formed a bent airborne transport path by redirecting the flow direction at the intersections of multiple straight acoustic-streaming paths.
A synthesized ultrasonic radiation aperture composed of multiple ultrasonic phased array modules was defined as a single unit, and two such units were employed.
Each unit generates an ultrasonic Bessel beam, and two straight acoustic streaming paths are induced along its beam axis.
Airborne gases and particles transported to the intersection by one (the first) acoustic streaming are accelerated toward the other (the second) acoustic streaming, thereby redirecting the transport flow and forming a coalesced bent airborne transport path.
We experimentally demonstrated that appropriate control of the acoustic-intensity profile along the beam is essential for the successful transition of transported particles from the first streaming path to the second.
Furthermore, by controlling the propagation directions of the two beams, we demonstrated two-degree-of-freedom electronic control of the bent acoustic-streaming-induced transport path.
The primary scientific contribution of this study is the demonstration of a narrow aerial transport path with its direction abruptly changing by more than 90$^\circ$, away from any physical boundary.
The results of this study will enable a route-based air transport method composed of multiple acoustic streaming segments.
The airborne airflow control demonstrated in this study complements the conventional global ventilation and air-conditioning systems by introducing remote and localized air transport paths.
As a result, it may enable spatially precise air control with fewer dead zones, beyond what can be achieved using current techniques.

\begin{figure}[h]
\centering
\includegraphics[width=\columnwidth]{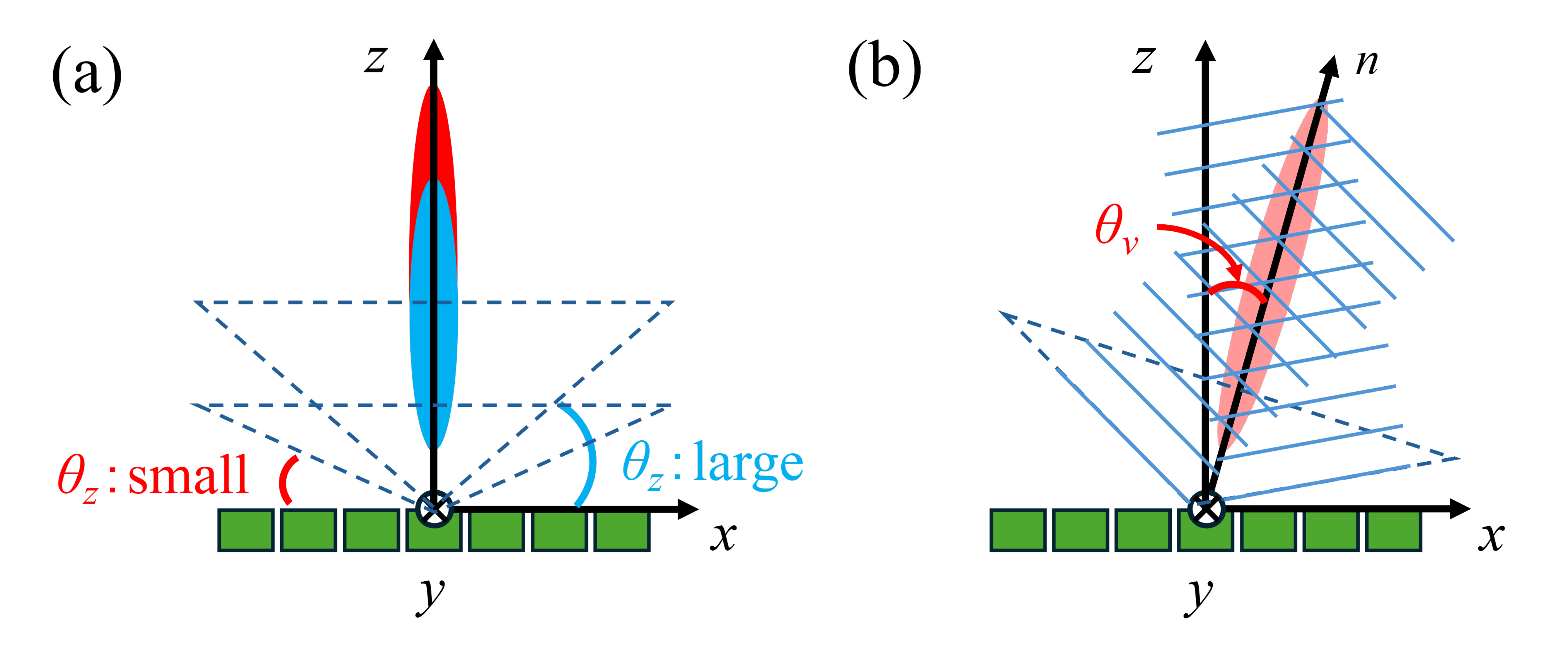}
\caption{\label{fig:Bessel} Control parameters of acoustic Bessel beams. (a) Effect of the cone angle on the acoustic intensity peak position. (b) Effect of beam tilting on the propagation direction.}
\end{figure}

In this study, Eckart streaming was utilized, which is known to be modeled as an incompressible flow.
Its volumetric driving force $\bm{F}$ is often modeled as follows\cite{Kamakura1999}:
\begin{equation}
\bm{F} = \frac{2\alpha}{\rho_0 c_0}\bm{I} 
\label{eq:driving_force}
\end{equation}
where $\bm{I}$ is the acoustic intensity, and $\rho_0$, $\alpha$, and $c_0$ denote the density of air where there is no sound, the acoustic attenuation coefficient of air, and the velocity of a small-amplitude sound, respectively.
Eq.~\eqref{eq:driving_force} indicates that the driving force direction is identical to that of the acoustic intensity vector, i.e., the propagation direction of the sound wave.
Based on this principle, a narrow-cross-sectional acoustic Bessel beam with a conical wavefront\cite{Hasegawa2017} was generated in this study, and acoustic streaming was induced along its propagation direction.
We formed this beam using an ultrasonic phased array (AUTD3)\cite{Suzuki2021}.
This device contains a rectangular ultrasonic radiating aperture measuring 182.7 mm $\times$ 142.1 mm, in which 249 individually phase-controllable 40 kHz ultrasonic transducers (T4010A1, Nippon Ceramic Co., Ltd.) are arranged in a grid pattern.
Here, the cone angle $\theta_z$ of the beam is a parameter determining the beam depth $z_c$ (the position at which the acoustic intensity becomes approximately maximal), which is expressed by the following equation when the array aperture is regarded as a circular aperture with radius $A$ \cite{Hasegawa2017}:
\begin{equation}
z_c = \frac{A}{4\tan\theta_z}.
\label{eq:beam_depth}
\end{equation}
By controlling the cone angle $\theta_z$, the peak position of the acoustic intensity can be adjusted (Fig.~\ref{fig:Bessel}(a)).
In addition, the propagation direction of the Bessel beam can be steered by rotating the generated conical wavefront through phase control of the transducers (Fig.~\ref{fig:Bessel}(b)).

\begin{figure}[h]
\centering
\includegraphics[width=0.75\columnwidth]{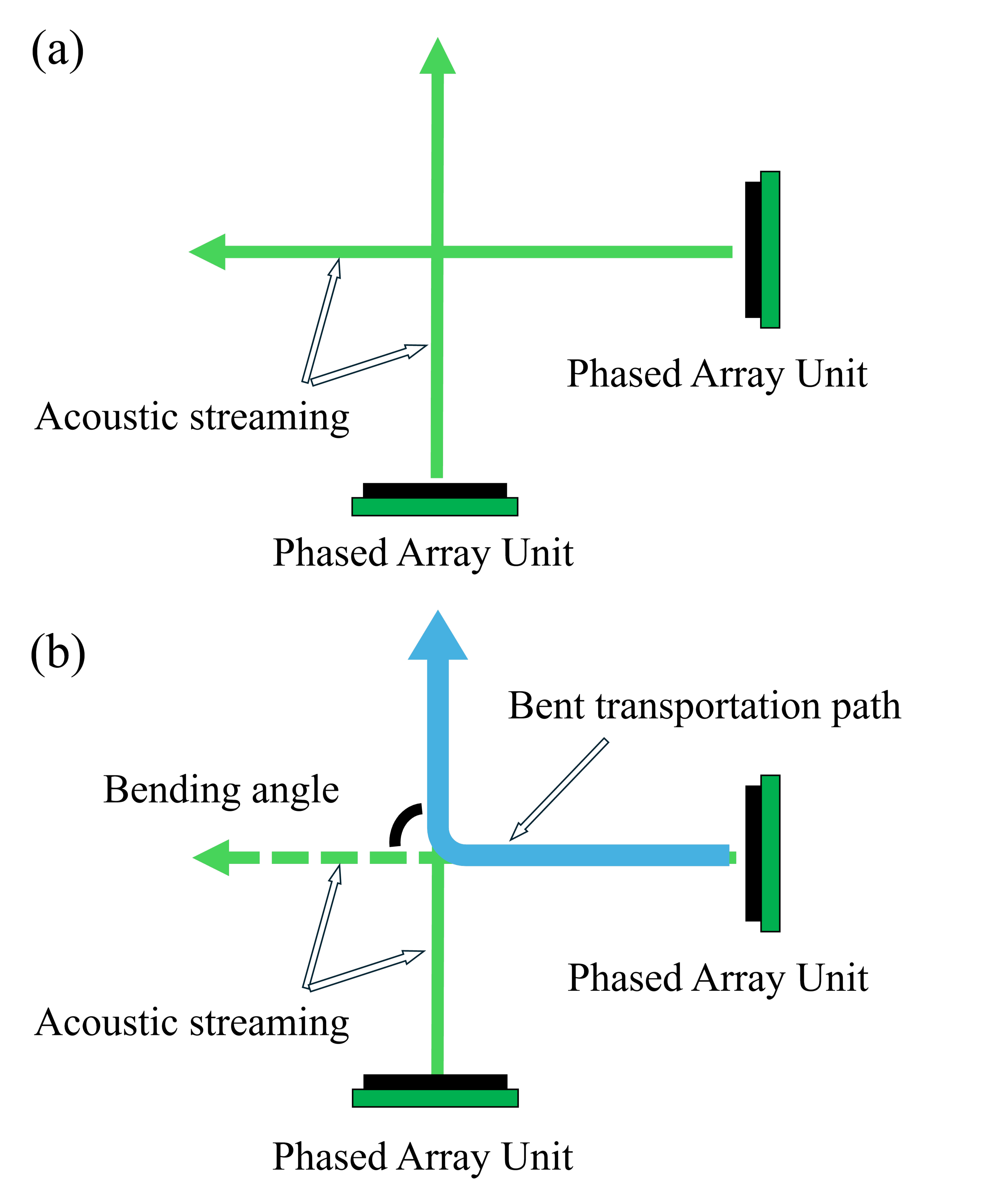}
\caption{Schematic illustration of the formation of a bending transport trajectory by crossing two acoustic streaming paths.}
\label{fig:bending_trajectory}
\end{figure}

In this study, two straight acoustic streaming paths generated by two Bessel beams are intersected.
The objective is to transport airborne gases and particles by first carrying them along an initial straight trajectory, then causing them to change direction at the intersection of the two flow fields, and finally transferring them to the second trajectory, thereby transporting them along the bent path formed by the two beams.
Each unit consists of four airborne ultrasonic phased arrays arranged in a 2-row by 2-column configuration.
As shown in Fig.~\ref{fig:bending_trajectory}, the phased array units were rotated by 45$^\circ$ within the aperture plane to prevent the grating lobe beams from interfering with the flow generated by the main lobe.

By adjusting the cone angle and intensity of the Bessel beam, the spatial profile of the acoustic flow path acceleration can be controlled.
As will become clear in the experiment described below, this profile determines how the two flows interact, and this fundamentally affects the efficiency of transport.
Furthermore, by tilting the propagation direction of each Bessel beam, the transport path can be electronically controlled with two degrees of freedom.
We experimentally demonstrate that this enables the flexible generation of airborne transport paths that avoid obstacles according to their locations in the environment.

\begin{figure}[t]
\centering
\includegraphics[width=0.75\columnwidth]{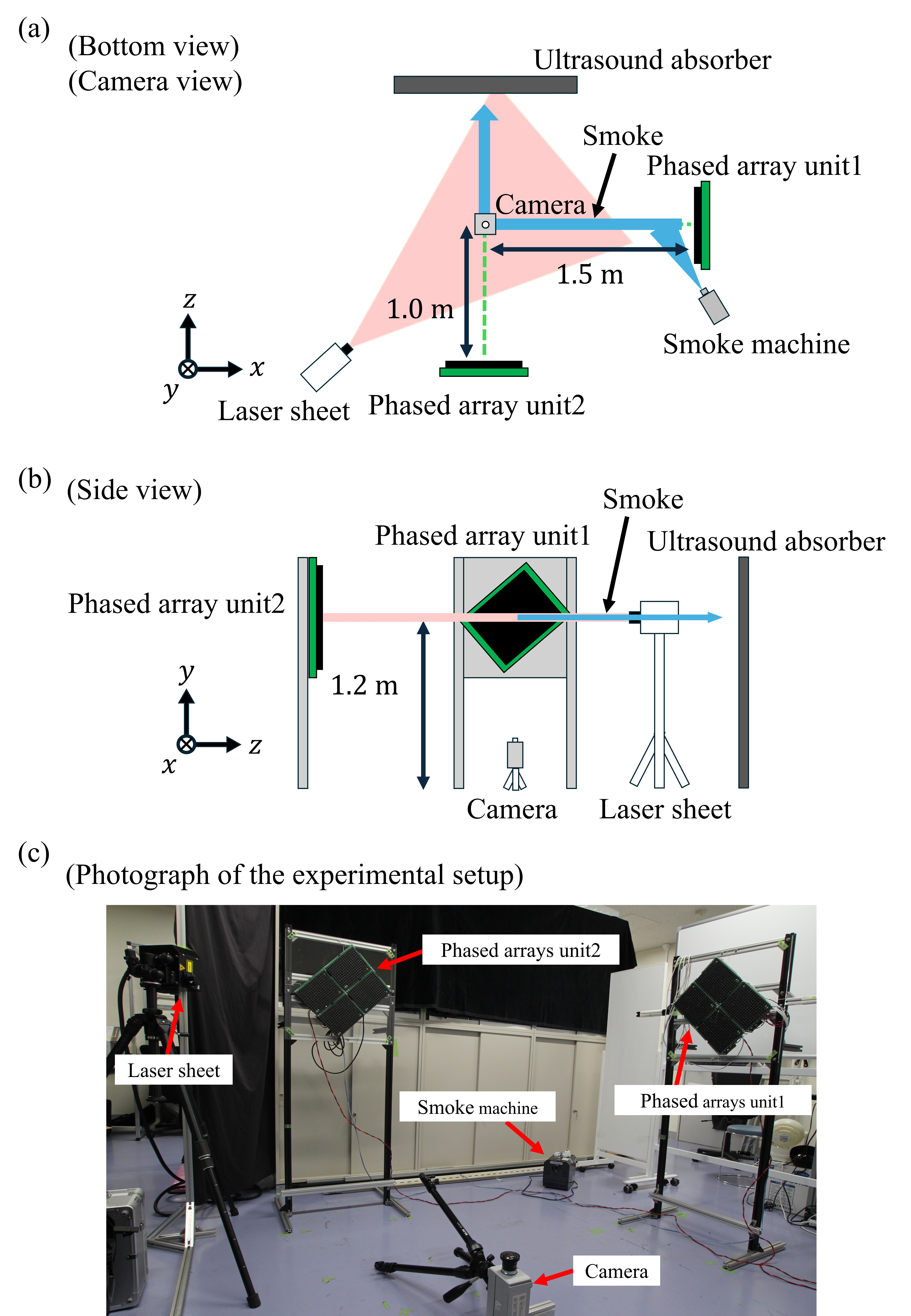}
\caption{Experimental setup; (a) bottom view, (b) side view, and (c) photograph of the setup. Since the high-speed camera captured images from below, the PIV results correspond to the bottom view.}
\label{fig:experimental_setup}
\end{figure}

Particle Image Velocimetry (PIV) was employed to visualize the flow fields generated by acoustic streaming and to analyze the velocity distributions and streamlines.
In the experiments, smoke generated by a smoke machine (PS-2006, Dainichi Co., Ltd., Japan) was used as tracer particles, and cross-sectional images of the flow field were visualized using a laser sheet parallel to the ground.
The velocity vector field of the acoustic streaming was calculated from the PIV results, and the velocity distributions and streamlines were analyzed.
For the PIV, we used a high-speed camera (k6, Kato Koken Co., Ltd., Japan) set to a frame rate of 250~fps and a laser sheet with a wavelength of 638~nm (KLD-V-U, Kato Koken Co., Ltd., Japan).
Fig.~\ref{fig:experimental_setup} shows the experimental setup used in this study.
In this experiment, two airborne ultrasonic phased-array units were used to generate ultrasonic Bessel beams.

Smoke was released near Unit 1 and transported toward the intersection by the acoustic streaming.
Subsequently, near the intersection, the smoke was transferred into the acoustic streaming associated with a Bessel beam generated by Unit 2 and propagating in a different direction.
The distance from Array Unit 1 to the intersection was set at 1.5~m, and the distance from Array Unit 2 to the intersection was set at 1.0~m.
The flow fields generated by each array unit were located 1.2~m above the floor, and the laser sheet was adjusted to coincide with this height.
The high-speed camera was positioned below the laser sheet and used to capture images from the ground looking upward. Consequently, the images used for PIV analysis and the resulting velocity vector fields correspond to a bottom-view representation of the experimental setup.

We conducted experiments to generate a bent airborne acoustic streaming transport path.
As a result, it was demonstrated that the formation of the bending trajectory varied significantly depending on the acceleration profiles, output amplitudes, and the relative positions of the beams.
Fig.~5(a-1)–(a-5) show how these parameters were varied in the experiments.
The green dashed arrows in the figure indicate the positions and propagation directions of each beam.
The red ellipses indicate the locations along the propagation paths of the respective beams where the acoustic intensity becomes relatively high.
These locations can be adjusted by controlling the cone angle of the beam, thereby determining the acceleration profile along the acoustic-streaming transport paths.
The beam parameters corresponding to each condition are shown in Table~\ref{tab:drive_conditions}.
Fig.~\ref{fig:velocity_streamlines} shows the PIV velocity fields obtained for each condition and the streamlines calculated from them.
\begin{figure}[h]
\centering
\includegraphics[width=\textwidth]{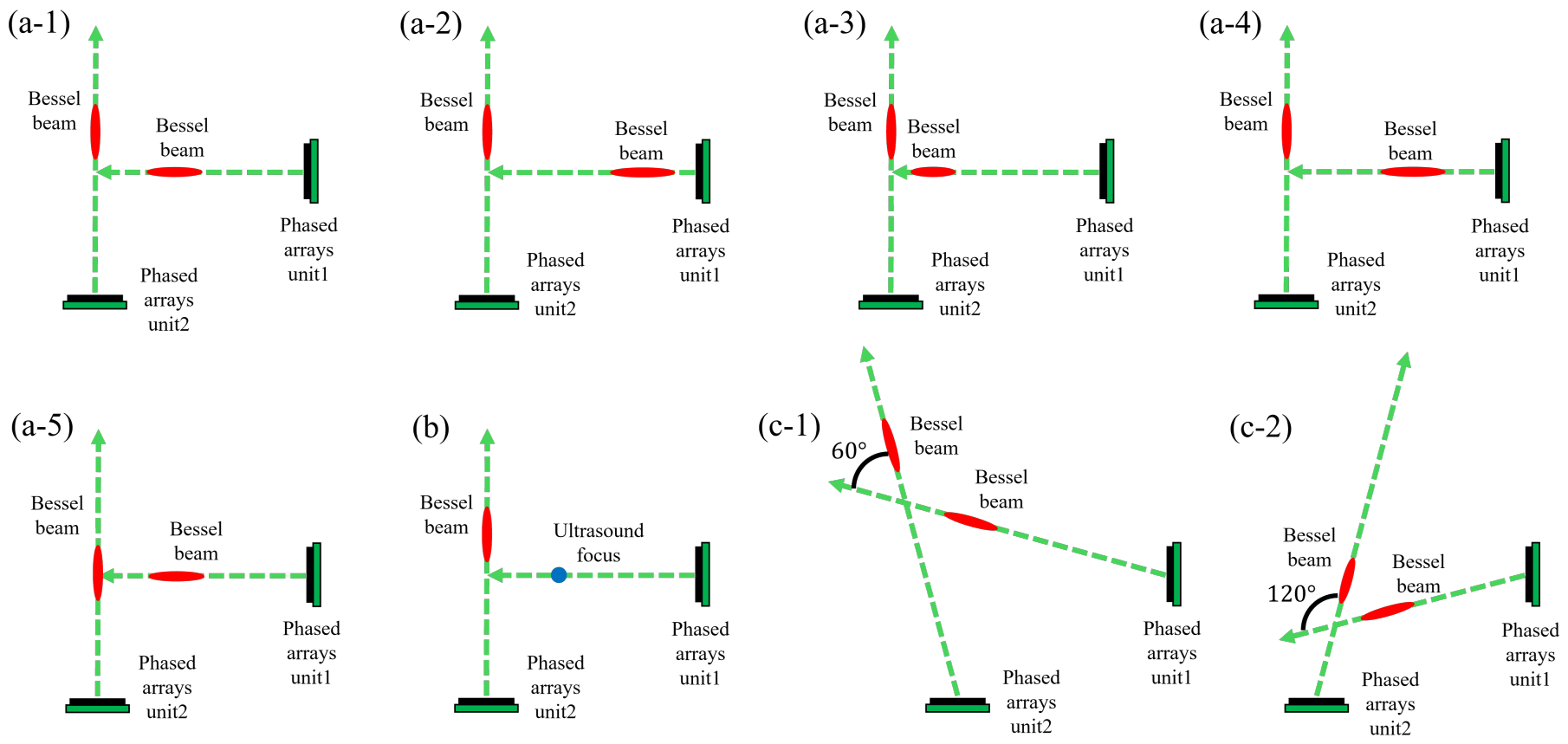}
\caption{Schematic illustrations of beam configurations for each experimental condition. Dashed arrows indicate beam propagation directions, and colored ellipses indicate regions where the acoustic intensity is relatively high.}
\label{fig:beam_configurations}
\end{figure}

\begin{table}
\caption{\label{tab:drive_conditions} Experimental conditions with different drive profiles for Array Unit 1 and Array Unit 2. }
\begin{tabular}{cccccc}
& & \multicolumn{2}{c}{Unit 1} & \multicolumn{2}{c}{Unit 2} \\ \cline{3-4} \cline{5-6} Condition & Bending angle & Cone angle & Output & Cone angle & Output \\ \hline
(a-1) & $90^\circ$ & $8^\circ$ & 50\% & $5^\circ$ & 100\% \\
(a-2) & $90^\circ$ & $15^\circ$ & 50\% & $5^\circ$ & 100\% \\
(a-3) & $90^\circ$ & $5^\circ$ & 100\% & $5^\circ$ & 100\% \\
(a-4) & $90^\circ$ & $12^\circ$ & 70\% & $5^\circ$ & 100\% \\
(a-5) & $90^\circ$ & $8^\circ$ & 50\% & $6^\circ$ & 100\% \\
(c-1) & $60^\circ$ & $7^\circ$ & 65\% & $3^\circ$ & 100\% \\
(c-2) & $120^\circ$ & $12^\circ$ & 50\% & $6^\circ$ & 100\% \\
\end{tabular}
\end{table}

\begin{figure*}
\centering
\includegraphics[width=\textwidth]{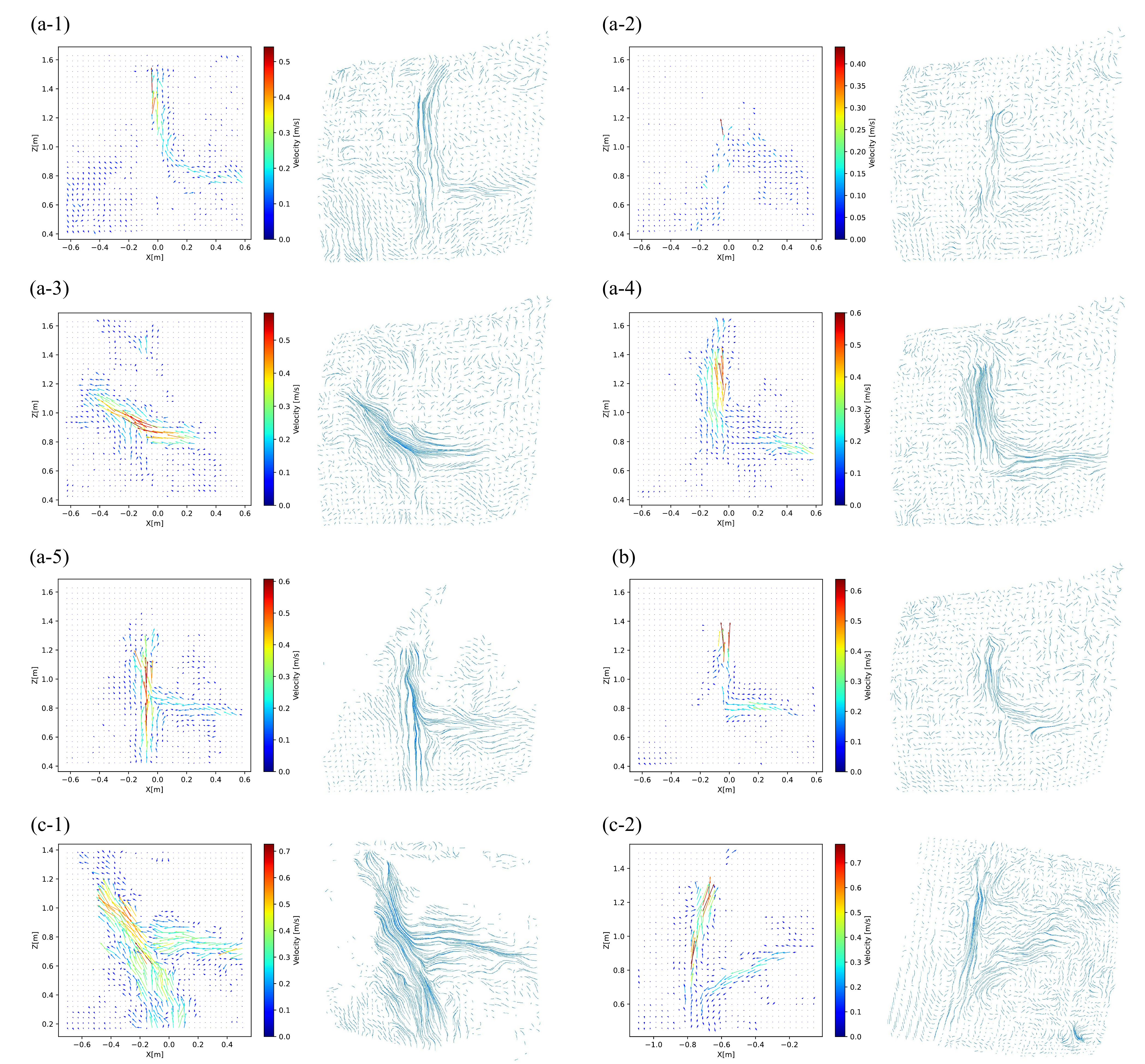}
\caption{\label{fig:velocity_streamlines}Velocity distributions and streamlines for each experimental condition. }
\end{figure*}

\begin{figure}
\centering
\includegraphics[width= 0.75\columnwidth]{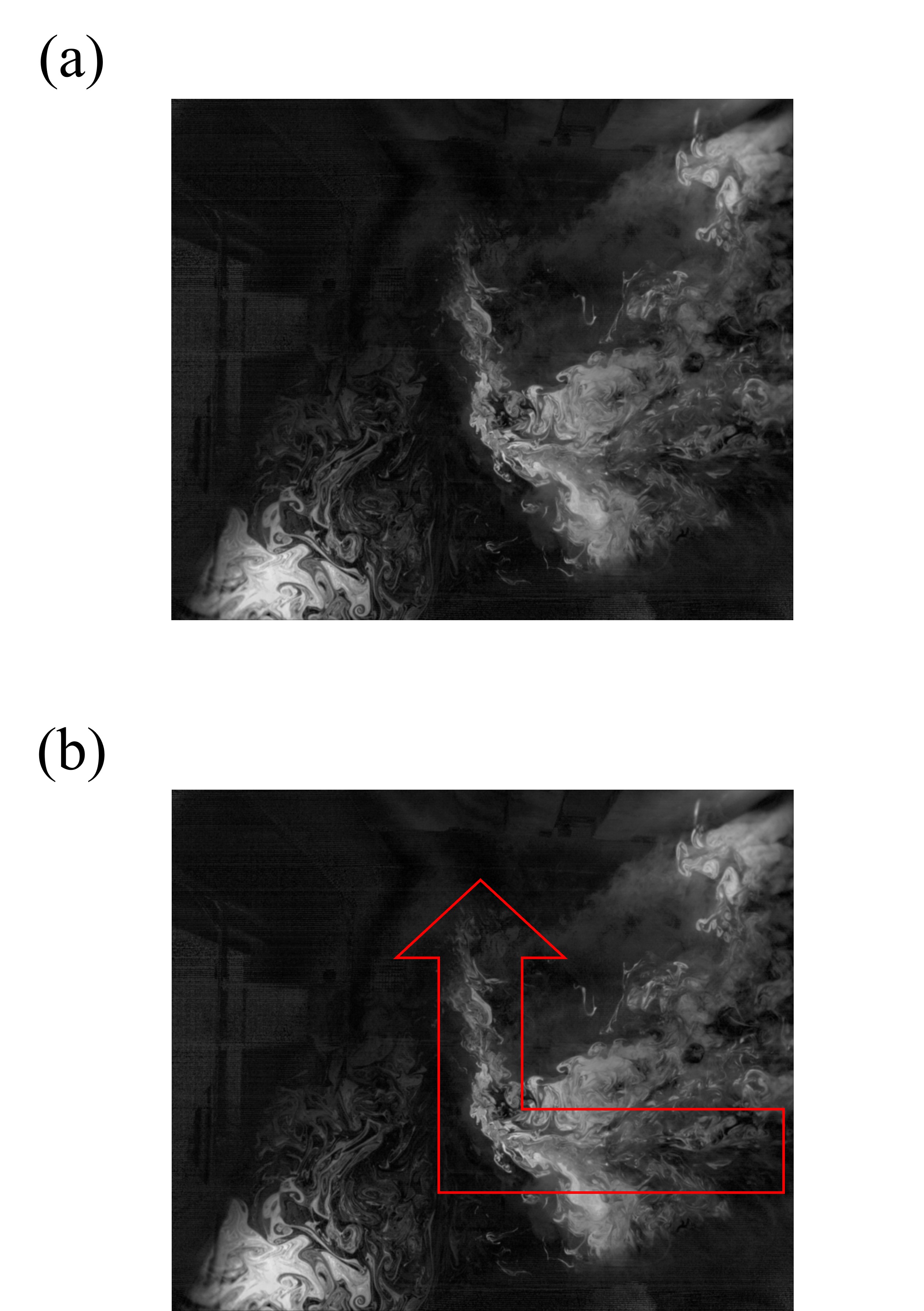}
\caption{\label{fig:smoke_visualization}Smoke visualization of the bent transport trajectory under condition (a-1). (a) Original image. (b) Transport direction indicated by red arrows. }
\end{figure}

First, by experimentally adjusting the beam parameters, we established a condition under which transit could be successfully observed at a deflection angle of 90$^\circ$ (Fig.~\ref{fig:smoke_visualization}). 
This condition is denoted as (a-1).
Next, condition (a-2) corresponds to the case in which the high-acoustic-intensity region of the first beam was shifted farther from the intersection, thereby increasing the deceleration distance before reaching the intersection.
In this case, because the deceleration near the intersection was significant, much of the smoke dispersed before reaching the intersection, weakening the flow toward it.
As a result, the transit observed under condition (a-1) was no longer observed.
Similarly, condition (a-3) corresponds to the case in which the high-acoustic-intensity region of the first beam was shifted closer to the intersection than in condition (a-1), while the beam output amplitude was increased to the maximum. In contrast to condition (a-2), the flow was accelerated until just before the intersection.
In this case, even after passing through the intersection, a velocity component in the direction of the flow generated by Array Unit 1 remained, resulting in an insufficient transition into the flow generated by Array Unit 2.
Furthermore, the two acoustic streaming paths interfered with each other, causing an unintended diagonal flow.

These results show that, to achieve proper transit, the acceleration field profile must be designed so that the transported smoke does not disperse before reaching the second flow, and so that the two flows do not interfere with each other.
Condition (a-4) corresponds to a case in which the velocity of the first acoustic streaming was increased while satisfying these requirements. Appropriate transit was maintained by increasing the beam power while shifting the high-acoustic-intensity region slightly farther from the intersection than in condition (a-1).
Since there are cases where, for practical reasons, it is desirable to transport air at the highest possible flow velocity, determining such conditions based on the two requirements mentioned above is of practical significance.
As another condition, condition (a-5) was designed such that the first acoustic streaming was connected to the middle section of the second ultrasonic beam.
In this case, transit was successfully achieved. However, the smoke transported by the first acoustic stream slid on the second acoustic stream, resulting in somewhat wavy streamlines.
Although bent flows were generated using acoustic Bessel beams in the above experiments, focused beams that converge to a single point are more commonly used in airborne ultrasound research (Fig.~\ref{fig:beam_configurations}(b)).
We conducted another experiment, replacing the first Bessel beam with an ultrasound focus (condition (b)). 
In this case, a clearly observable flow was maintained over approximately 0.4~m along the second acoustic streaming path, which was shorter than that under condition (a-1) using Bessel beams ranging over 0.6~m.
Note that 0.6 m represents the boundary of the measurement region in this experiment and does not indicate the upper limit of the range within which flow is formed by a Bessel beam.
These results confirmed that, under the present experimental conditions, Bessel beams can transport smoke over a longer distance than focused beams.

Finally, two additional cases of acoustic streaming transport paths with bending angles other than 90$^\circ$ were investigated.
According to the conditions for avoiding interference from the grating lobes and keeping the transport distance from array unit 2 within 2.5~m, the bending angles were set to 60$^\circ$ for condition (c-1) and 120$^\circ$ for condition (c-2) (Fig.~\ref{fig:beam_configurations}(c-1) (c-2)).
Under condition (c-1), the transport direction changed in the vicinity of the intersection, and a bent transport path of approximately 60$^\circ$ was formed.
Under condition (c-2), the transport direction changed by more than 90$^\circ$ in the vicinity of the intersection, and a bent transport path of approximately 120$^\circ$ was formed.
From these results, it was confirmed that bent transport paths can be formed through the intersection of two acoustic streaming paths for both bending angles of 60$^\circ$ and 120$^\circ$.

A comparison of conditions (a-1) and (a-4) shows that, although the flow velocity before bending is higher in the latter than in the former, the flow toward the intersection and the streamlines after bending exhibit greater spreading.
Therefore, there may be a trade-off between the transport velocity before the transit and the concentration of the flow after the transit.
In condition (a-5), where the location at which the flow driven by Array Unit 2 became stronger was shifted closer to the intersection, the transition of the flow and the subsequent acceleration after bending occurred over a shorter distance than in the reference condition (a-1). However, greater disturbance of the streamlines was observed in the vicinity of the intersection.
These results suggest that the beam position of Array Unit 2 influences both the post-bending acceleration process and the smoothness of the change in transport direction, and that a trade-off may exist between these two factors.
Based on these results, it is suggested that the settings for Array Unit 1 primarily affect the transport speed and flow spread prior to transit, while the settings for Array Unit 2 primarily affect the acceleration process and the smoothness of the direction change after transit.
The results under conditions (c-1) and (c-2) suggested that transport is possible in a direction that includes a rearward component relative to the inflow direction, thereby expanding the range of possible transport paths that can be formed using this method.
These results demonstrate that bent transport paths can be formed at least at both ends of the investigated range. However, they do not imply continuity of transport performance with respect to bending angle, nor do they indicate equivalent transport performance at different bending angles.

In this study, we proposed a method for forming a bent meter-scale airborne gas transport path by intersecting two independently controlled 
straight aerial acoustic streaming paths.
The experimental results confirmed that appropriate adjustment of the inflow velocity at the intersection enabled successful gas transportation along the bent path.
Transport paths that are not perpendicular were also generated. 
On the other hand, all beam parameters in this study were determined through experimental trial and error. Therefore, from a practical standpoint, it would be desirable to establish a method for theoretically determining appropriate parameters.
To achieve this, a reliable numerical simulation method for meter-scale aerial acoustic streaming is needed, which has not been definitively established, remaining an important challenge.
In addition, quantifying the relationship between the sound field and the flow field and establishing a design methodology for determining beam parameters to generate a desired transport path with given characteristics are future issues to be addressed.





\nocite{*}

\bibliographystyle{amsplain}
\bibliography{aipsamp}

\end{document}